\documentclass[aps,twocolumn,superscriptaddress,amsmath,amssymb,nolongbibliography,floatfix]{revtex4-2}

\usepackage{graphicx}% Include figure files
\usepackage{dcolumn}% Align table columns on decimal point
\usepackage{bm}% bold math
\usepackage{hyperref}% add hypertext capabilities
\usepackage[mathlines]{lineno}% Enable numbering of text and display math
\usepackage{float}
\usepackage{mathtools}

\newcommand{\polK}{\boldsymbol{\varepsilon}_{\mathbf{k}}}
\newcommand{\allK}{\mathbf{k}\boldsymbol{\varepsilon}_{\mathbf{k}}}

\hypersetup{
	colorlinks=true,
	linkcolor=blue,
	citecolor=blue,
	urlcolor=blue
}

\renewcommand{\Re}{\operatorname{Re}}
\renewcommand{\Im}{\operatorname{Im}}

\begin{document}

\title{Optical potential shaping and photon recoil suppression through coherent scattering}

\author{Carlos Gonzalez-Ballestero}
\affiliation{Institute for Theoretical Physics and Vienna Center for Quantum Science and Technology (VCQ), TU Wien, 1040 Vienna, Austria}

 \author{Iurie Coroli}
\affiliation{University of Vienna, Faculty of Physics, Vienna Center for Quantum Science and Technology (VCQ), 1090 Vienna, Austria}

\author{Uro\v{s} Deli\' c}
\email{uros.delic@tuwien.ac.at}
\affiliation{Vienna Center for Quantum Science and Technology (VCQ), Atominstitut, TU Wien, 1020 Vienna, Austria}

\date{\today}

\begin{abstract}
Optical cavities can enhance light scattering and light-matter interaction. Although cavity optomechanical interaction has led to ground-state cooling of atoms or dielectric nanoparticles, the heating caused by photon recoil still limits the duration of quantum protocols in optical traps. Here, we show that optical cavities can also suppress light scattering off dielectric nanoparticles or atoms due to a cavity-induced optical delay. We calculate a reduced photon recoil heating rate by nearly two orders of magnitude in existing cavities, leading to coherence times longer than 0.5 ms in a still-persistent optical trap. Furthermore, by changing the drive-cavity detuning, the effective trap stiffness can be varied from four orders of magnitude above free space tweezer stiffness, to a strong inverted harmonic potential. Using cavity engineering of photon recoil and trapping potentials, we show that ground-state cooling to occupations well below 0.1 phonons can be obtained for a range of nanoparticle radii. These results establish a variety of novel motional state engineering techniques that can be achieved with optical cavities.
\end{abstract}

\maketitle

\section{Introduction}

Polarizable objects illuminated by light -- far-detuned atoms, molecules, and dielectric nanoobjects smaller than the light wavelength -- scatter light into free space like dipole emitters. The emitted photons carry away the information about the object's position and simultaneously induce momentum diffusion, leading to motional decoherence due to photon recoil. Since the advent of optical trapping, researchers have theoretically explored tunability of recoil heating of atoms in dipole traps \cite{GordonAshkin} and lattices \cite{PichlerRecoil}, showing that it remains constant regardless of trapping with red- or blue-detuned light. The geometric pattern of information loss into free space can also be numerically calculated, as it was done for dielectric nano- \cite{TebbenjohannsPRA} and microparticles \cite{MaurerMiePRA}. Information collection can then be optimized either by using squeezed light to lower the detection noise \cite{CarlosPRX} or by increasing the collection efficiency of the scattered light through reflection off a hemispherical mirror \cite{Cerchiari2024, GajewskiPRR}.

The properties of the emitted light field and, subsequently, photon recoil can be completely altered if the density of available optical modes is changed. For example, by placing the object within an optical cavity mode resonant with the drive light, that mode can become a preferential channel for coherent scattering of light, which is the well-known Purcell effect  \cite{Purcell1946}. For a resonant drive, this gives rise to an overall enhancement of the total scattering rate if the dipole is placed at a cavity antinode and no change to the total scattering rate at a cavity node \cite{Motsch2010, Tanji-Suzuki2011, RuesinkNanoantenna}. Particularly extreme cavity designs can also modify and suppress recoil heating. For example, if the object is trapped within a microcavity, which collects a large solid angle of the dipole scattering, recoil into free-space modes is decreased \cite{Lednev}. Radiation can also be fully inhibited if no cavity modes are available to support scattering. This can be achieved by using cavities shorter than half the dipole transition wavelength, thereby suppressing spontaneous emission and narrowing the transition linewidth \cite{Dehmelt1985, Kleppner1985, JheMeschedeHaroche}. Suppressed photon recoil has also been demonstrated by using a cavity with a decay rate lower than the recoil frequency $\omega_r=\hbar k^2/2m$, which is on the order of a few kHz for atoms \cite{HemmerichAtomBelowRecoil}. However, trapped dielectric objects with a mass of about $10^9~\text{u}$ ($\sim 10^{-18}~\text{kg}$) have a recoil frequency at the level of a few mHz, far below the cavity decay rate of readily available optical cavities. Engineering cavity optomechanical interactions that significantly reduce photon recoil, regardless of the nature and size of the scatterer or cavity geometry, would extend trap lifetimes, increase the purity of quantum states, and allow for longer quantum control protocols for the preparation of non-classical motional states.

In this work, we show that photon recoil heating can be suppressed by several orders of magnitude for a transversely driven polarizable object within a high-finesse Fabry-P\' erot cavity with realistic Purcell factors. The object -- specifically, a dielectric nanoparticle or a far-detuned atom -- becomes effectively ``cloaked" as the cavity conceals information about its motion from the environment. In the same configuration, we show that the sign and magnitude of the total trapping potential can be fully controlled, in analogy to changing the atom-light detuning in an optical dipole trap for far-detuned atoms. As a result, we can simultaneously strongly suppress recoil heating and obtain an enhanced optical trap stiffness. We propose an experiment to observe the effect of suppressed photon recoil heating by measuring significantly lower occupation numbers than in any experimental ground-state demonstrations.

In the following text, we focus on the theory of coherent coupling for a dielectric particle placed at a cavity antinode (Section \ref{sec:theory}). We show that the coherent amplitude of the cavity field and thus the total intensity at the object's position can be modified by the detuning between the drive and the cavity frequencies (Section \ref{sec:intensity}). We isolate the dynamics along the cavity axis and show that the sign of the optical potential can be tuned from positive to negative (Section \ref{sec:trapping}). We minimize the total intensity at the object's position, resulting in lower decoherence due to photon recoil and blackbody radiation (Section \ref{sec:recoil}). Finally, we show that the operation at this point would yield a highly pure quantum ground state of motion with extended coherence times (Section \ref{sec:cooling}).

\section{Cavity optomechanics by coherent scattering}\label{sec:theory}

Optical cavities have long been used to cool the motion of polarizable objects without addressing their internal transitions. In analogy to Doppler cooling, the cavity assumes the role of the atomic transition; therefore, driving the cavity through a cavity mirror with a red-detuned laser results in cavity cooling of polarizable objects down to the occupations limited by the cavity decay rate $\kappa$ \cite{Horak1997, Vuletic2000}. However, the nonzero intracavity photon number enhances the total photon recoil rate, thus leading to a larger mechanical decoherence rate than for an object in free space. In contrast to this ``dispersive" interaction, polarizable objects such as Rayleigh scatterers allow for a completely different configuration where the cavity can be populated only by the light scattered off the object, for example, by applying a drive transverse to the cavity. The resulting ``coherent coupling" of the drive and cavity fields yields a different optomechanical interaction that couples the object's motion to the cavity electric field \cite{Vuletic2001, Nimmrichter2010, DelicPRL, CarlosPRA}, thus minimizing the intracavity intensity for an object placed at the cavity node. At this position, coherent coupling results in cavity cooling of ions \cite{Leibrandt2009}, neutral atoms \cite{Hosseini2017, Wang_Bragg}, and nanoparticles \cite{DelicPRL, WindeyPRL, DelicScience, RanfagniPRR, Piotrowski2D, Dania2025, Troyer2026}. Other applications of this interaction, such as using the combination of cavity and drive fields to modify and control the trapping potential and its implications for the photon recoil rates, remain completely unexplored.

\begin{figure}[ht!]
    \centering
    \includegraphics[width=0.9\linewidth]{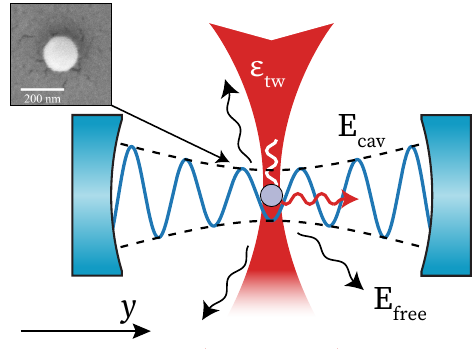}
    \caption{\textbf{Experimental setup under consideration.} A polarizable object, for example, a silica nanoparticle (inset) or a single atom, is trapped in an optical tweezer field $\boldsymbol{\mathcal{E}}_{\rm tw}$ (red) placed within an optical cavity field $\boldsymbol{E}_{\rm cav}$ (blue wave). The cavity mode is driven only by the tweezer field scattered off the object into the cavity. Residual scattering into free space is modeled by a continuum of optical modes $\boldsymbol{E}_{\rm free}$.}
    \label{fig0}
\end{figure}

The general interaction between light and a polarizable object much smaller than the wavelength is described by the dipole interaction Hamiltonian
$\hat{H}_{\rm int} = -\alpha\hat{\mathbf{E}}_{\rm tot}^2(\hat{\mathbf{R}})/2$
with the object's polarizability $\alpha $ and the total field $\hat{\mathbf{E}}_{\rm tot}$ consisting of all driven and free electromagnetic modes. The explicit dependence of the Hamiltonian $\hat{H}_{\rm int}$ on the object's position $\hat{\mathbf{R}}$ emphasizes that we will focus on the optomechanical interaction. From this point on, we assume a general case where the object interacts with a single cavity mode with field $\hat{\mathbf{E}}_{\rm cav}$ at a frequency $\omega_\mathrm{c}$ and with a cavity decay rate of $\kappa$, a transverse drive field $\boldsymbol{\mathcal{E}}_{\rm tw}$ driven by two counter-propagating lasers at a frequency of $\omega_\mathrm{0}$, and a continuum of free-space modes with field $\hat{\mathbf{E}}_{\rm free}$ (Fig. \ref{fig0}). The total dipole interaction Hamiltonian can be broken up into the following terms:
\begin{eqnarray}\label{Hint}
    \hat{H}_{\rm int} &=& \underbrace{-\frac{\alpha}{2}\boldsymbol{\mathcal{E}}^2_{\rm tw}(\hat{\mathbf{R}})}_{\rm I}~\underbrace{-\frac{\alpha}{2}\hat{\mathbf{E}}_{\rm cav}^2(\hat{\mathbf{R}})}_{\rm II}~\underbrace{-\frac{\alpha}{2}\hat{\mathbf{E}}^2_{\rm free}(\hat{\mathbf{R}})}_{\rm III}\nonumber\\
    &&~\underbrace{-\frac{\alpha}{2}\left(\left(\hat{\mathbf{E}}_{\rm cav}(\hat{\mathbf{R}})+\boldsymbol{\mathcal{E}}_{\rm tw}(\hat{\mathbf{R}})\right)\hat{\mathbf{E}}_{\rm free}(\hat{\mathbf{R}})+\text{H.c.}\right)}_{\rm IV}\nonumber\\
    &&~\underbrace{-\frac{\alpha}{2}\left(\hat{\mathbf{E}}_{\rm cav}(\hat{\mathbf{R}})\boldsymbol{\mathcal{E}}_{\rm tw}(\hat{\mathbf{R}})+\text{H.c.}\right)}_{\rm V}.
    \label{eq.total}
\end{eqnarray}
The exact expressions of the electric fields are written in the Appendix \ref{AppHamiltonian}.

This simple configuration of modes yields all known optomechanical effects with a polarizable object. The first term in Eq. \eqref{eq.total} is responsible for the optical trapping in the absence of an optical cavity, while the second term yields the dispersive interaction with a driven cavity mode. The third term is the scattering of thermal photons off the object into other free space modes. The fourth term couples the cavity and tweezer modes with the environment and is responsible for (i) the photon recoil due to the scattering of both modes into free space, (ii) the modification of the cavity decay rate due to the scattering of the coherent part of the cavity field, and (iii) dissipative optomechanical coupling arising from the interaction between the cavity mode and motion mediated by scattered free space photons.

When the tweezer electric field $\boldsymbol{\mathcal{E}}_{\rm tw}$ is detuned by $\Delta=\omega_\mathrm{c}-\omega_0$ from the cavity resonance and has a nonzero polarization overlap with the cavity electric field, it acts as the transverse drive of the cavity, as coherently scattered light off the object populates the cavity from within. The scattering is well-described by the fifth term in the Hamiltonian \eqref{eq.total}, which yields the coherent cavity field amplitude
\begin{equation}
\alpha_c=i\frac{\Omega_d}{\frac{\kappa'}{2}+i\Delta'}\cos(k_c y_0).
    \label{eq.alpha}
\end{equation}
It depends on the position $y_0$ of the drive focus along the cavity standing wave with a wavenumber $k_c$, and drive amplitude $\Omega_d=\alpha E_0 E_{0c}/\hbar$ with $E_{0c}=\sqrt{\hbar\omega_{\rm c}/(2\varepsilon_0 V_{\rm c})}$, the single-sided tweezer electric field $E_0$, and the cavity mode volume $V_{\rm c}$. Note that we assume a modified cavity decay rate $\kappa'=\kappa + \kappa_{\rm scatt}$ that accounts for the cavity light scattering off the object into free space at a rate $\kappa_{\rm scatt}$. Furthermore, the detuning $\Delta'=\Delta - U_0$ is modified by the dispersive shift $U_0$ induced by the object, which can be compensated by renormalizing the drive frequency. The maximum intracavity amplitude is achieved for the object positioned at the cavity antinode, i.e., the intensity maximum. In general, the amplitude $\alpha_c$ is a complex number; its magnitude and phase can be tuned by the object's position, cavity detuning, and the transverse drive power \cite{CarlosPRA} (Section \ref{sec:intensity}). 

Optomechanical interaction by coherent scattering also stems from the interference of the drive field and the cavity electric field. It yields the linear optomechanical coupling rate $g_1=\Omega_dk_cr_{0y}\sin (k_cy_0)$ with the zero-point motion $r_{0y}=\sqrt{\hbar/2m\Omega_y}$, mass $m$, and effective frequency $\Omega_y$. The coupling rate is maximal for the object placed at a cavity node, where the cavity electric field has the largest slope. This interaction has been explored in detail in experiments with optically trapped silica nanoparticles \cite{DelicPRL, WindeyPRL}. The object also experiences quadratic coherent coupling with a rate $g_2=\Omega_d(k_cr_{0y})^2\cos (k_cy_0)$ and an additional trapping potential that depends on the coherent amplitude of the cavity field. These effects are maximal for the object positioned at a cavity antinode. As the magnitude, sign, and phase of the coherent amplitude can be fully controlled, coherent quadratic coupling allows for the manipulation of optical potentials beyond the typical optical traps (Section \ref{sec:trapping}). Furthermore, as the cavity field and the transverse drive are now correlated, it is impossible to separate the two contributions to the photon recoil heating in term IV in Eq. \eqref{eq.total} (Section \ref{sec:recoil}). Therefore, the cavity mode strongly modifies the optical mode density for the scattering, which can be used to control the optical trapping and photon recoil. In the following text, we focus on the dynamics resulting from positioning the object at a cavity antinode ($\cos (k_cy_0)=1$), where the linear coupling rate is $g_1\equiv 0$.

\section{Coherent amplitude of the cavity field}\label{sec:intensity}

Eq. \eqref{eq.alpha} shows the steady-state cavity amplitude $\alpha_c$ obtained from the system dynamics based on Hamiltonian \eqref{eq.total}. This expression, as well as the dispersive shift $U_0$ and the additional cavity decay rate $\kappa_{\rm scatt}$, can also be recovered from mode matching of the far-field dipole radiation with the Gaussian beam envelope of the cavity mode with a waist $W_c$ \cite{Tanji-Suzuki2011, Motsch2010, DelicPhD}. The scattered electric field into a Gaussian mode $\mathcal{M}$ is given by $E_{\mathcal{M}}=i\beta E_0$ with the mode overlap $\beta=k\alpha/ (W_c^2\varepsilon_0\pi)$. In this picture, the real and imaginary parts of $\beta$ correspond to dispersion and extinction, respectively. The dispersive cavity frequency shift $U_0=4\Re(\beta)\rm FSR$ and the additional cavity loss $\kappa_{\rm scatt}=8\Im(\beta)\rm FSR$ due to the object's presence can then be easily expressed as a function of $\beta$ and the cavity free spectral range $\text{FSR}=c/(2L_c)$.

Both in Eq. \eqref{eq.alpha} and the expression for $E_\mathcal{M}$, the imaginary unit $i$ in the scattered field -- a phase shift of $\pi/2$ -- arises from mode matching due to the Gouy phase of the cavity mode, which is not present in the dipole radiation field. The cavity induces an additional detuning-dependent delay of $\arctan(-2\Delta'/\kappa')$; in the limit of large blue (red) drive-cavity detuning $\Delta'/ \kappa'\ll -1$ ($\Delta'/\kappa'\gg 1$), the relative phase between the cavity and drive fields approximately amounts to $\pi$ ($0$) \textit{at the object's position} (Fig. \ref{fig:alpha}(a)), as shown in Appendix \ref{AppLangevin}. As we will show below, this effect is crucial to suppress the scattering and thus the recoil heating. The same physical principle has also been proposed for the suppression of atom fluorescence in \cite{Alsing1992} in the limit of $\kappa' \rightarrow 0$, while we use an exact expression in our work.

The intracavity photon number $|\alpha_c|^2$ is always positive and independent of the sign of the detuning. Assuming a single-sided cavity (one mirror is a perfect reflector), photons leak out through the output cavity mirror with a transmission $|t|^2=2\pi/\mathcal{F}$, and the ratio of the transmitted intensity $I_{\rm tr}$ to the drive intensity $I_0=\varepsilon_0 c|E_0|^2/2$ is (Fig. \ref{fig:alpha}(a)):
\begin{equation}
\frac{I_{\rm tr}(\Delta')}{I_{\rm 0}}=\frac{8|\beta|^2\mathcal{F}/\pi^2}{1+\left(\frac{2\Delta'}{\kappa'}\right)^2}.
\end{equation}
Therefore, there will always be non-zero intensity in the cavity transmission, while the populated cavity mode gives rise to the dispersive optomechanical interaction in term II of Hamiltonian \eqref{eq.total}.

 \begin{figure}[h!]
    \centering
    \includegraphics[width=\linewidth]{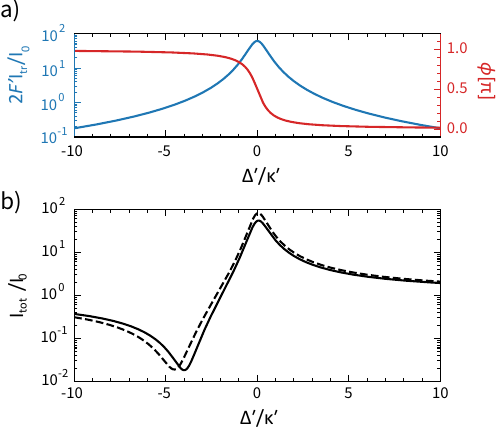}
    \caption{\textbf{Suppression and enhancement of the optical intensity at the object's position.} (a) The intensity of the cavity mode $2\mathcal{F}'I_{\rm tr}/I_0$ (blue line) is maximum at zero drive-cavity detuning. The intracavity field phase relative to the transverse drive phase $\phi$ (red line) approaches $\pi$ ($0$) for large negative (positive) detuning, leading to destructive (constructive) interference of the intracavity field and transverse drive at the object's position. (b) The total optical intensity at the position of the silica nanoparticle (solid line) or Rubidium atom (dashed line) relative to the drive intensity is shown as a function of the drive-cavity detuning. For the experimental parameters in the main text, the maximum suppression for the nanoparticle (atom) occurs for blue detuning of $\Delta'/\kappa'\approx -4$ ($\Delta'/\kappa'\approx -4.5$).}
    \label{fig:alpha}
\end{figure}

On the other hand, the total intensity at the object's position is given by the interference of the drive and the populated cavity field (Figure \ref{fig:alpha}(b)):
\begin{equation}
\frac{I_{\rm tot}(\Delta')}{I_0}=\left|1-i\frac{\alpha}{\hbar}\frac{E^2_{0c}}{\frac{\kappa'}{2}-i\Delta'}\right|^2=\left|1-i\frac{4\beta\mathcal{F}/\pi}{1-i\frac{2\Delta'}{\kappa'}}\right|^2,
\label{totalint}
\end{equation}
which depends on the total phase delay between the cavity and the drive fields. Due to the tunable relative phase between the fields, the light intensity that \textit{the object experiences} can be decreased or increased for large blue or red drive-cavity detuning, respectively. This is in stark contrast to the light leaving the cavity, which is an even function of the drive-cavity detuning $\Delta'$. The expression in Eq. \eqref{totalint} has a minimum value for a negative detuning
\begin{equation}
    \Delta_{\rm min}' = -\frac{\kappa'}{2}\frac{S+\sqrt{S^2+4}}{2},
\end{equation}
where, assuming $\Im(\beta)\approx 0$, we define a dimensionless parameter $S=4|\beta|\mathcal{F}'/\pi$ that depends on the properties of the cavity mode and the object, but not the drive field. The effective finesse $\mathcal{F}'$ takes into account that the object presents an additional scattering channel for the cavity mode. For a high-finesse cavity and a large scatterer, $S\gg 1$, such that the maximum intensity suppression
\begin{equation}
    \frac{I_{\rm tot}}{I_0}\left(\Delta_{\rm min}'\right) = \frac{(4/S^2)}{\left(1+\sqrt{1+(4/S^2)}\right)^2} \to 1/S^2
\end{equation}
is reached for $\Delta_{\rm min}'\to -S\kappa'/2$. Note that this leads to decreased scattered power off the object in any direction other than the cavity mode.

%\textcolor{red}{I'm confused: how can I note this? I though scattering into the cavity mode is also suppressed}

\begin{figure*}[ht!]
    \centering
    \includegraphics[width=\linewidth]{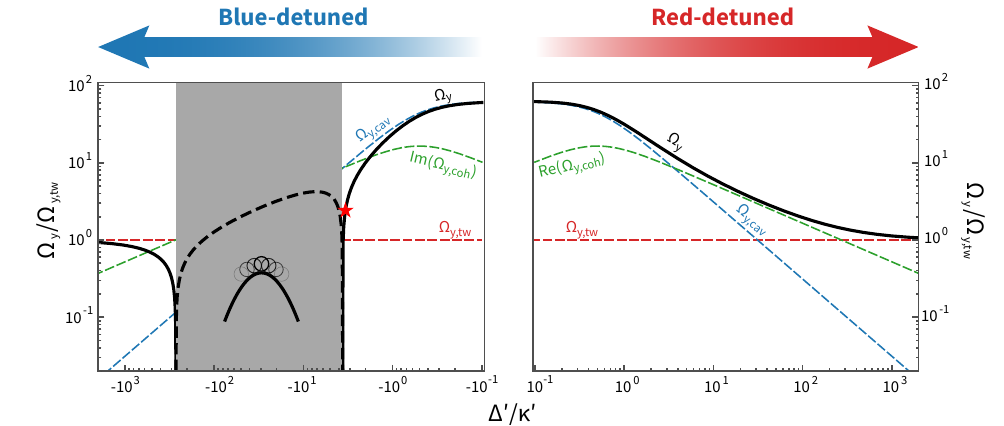}
    \caption{\textbf{Total mechanical frequency (solid black line)}, realized by potentials generated by the dipole interaction with the tweezer (dashed red line), cavity (dashed blue line), and the coherent cavity coupling (dashed green line), shown as a function of drive-cavity detuning $\Delta'/\kappa'$. On resonance, the strongly driven cavity standing wave increases the trap frequency by almost two orders of magnitude. For red-detuned drive laser ($\Delta'/\kappa'>0$), all potentials are positive, thus all frequencies are real and add up to the total mechanical frequency $\Omega_y$. The optical potential due to coherent cavity coupling $\Omega_{\mathrm{coh},y}^2$ is negative for a blue-detuned drive ($\Delta'/\kappa'<0$), such that the total frequency decreases by $\Im(\Omega_{y,\rm coh})$. For larger detunings, the total potential realizes an inverted harmonic potential (gray region). In that region, the dashed black line shows the absolute magnitude of the total frequency $|\Omega_y|/\Omega_{y,\rm tw}$.}
    \label{fig:freq}
\end{figure*}

In Figure \ref{fig:alpha}(b), we show the magnitude of the effect for two cases: (i) a single silica nanoparticle with a radius of $r=120~\text{nm}$ and refractive index $n=1.44$ in an optical cavity with the finesse $\mathcal{F}=430.000$, length $L_c=0.0198~\text{m}$, waist $W_c = 22~\mu\mathrm{m}$, and a wavelength of $\lambda_c=1550$ nm (solid line) \cite{Coroli_cavity}, and (ii) a single Rubidium-87 atom with the drive red-detuned to the D2 atomic transition at $\lambda_\mathrm{a}=780$ nm in a fiber microcavity with a finesse of $50.000$ and a waist of $4~\mu\text{m}$ (dashed line) \cite{LongMicrocavity}. For the nanoparticle, intensity suppression by a factor of $S^2\approx 55$ is achieved at the optimal detuning of around $\Delta_{\rm min}'/\kappa'\approx -S/2\approx -3.8$. For larger particles, but up to the limit given by the dipole approximation ($r\sim \lambda/10$), the optimal detuning increases such that the suppression factor can be as high as $10^3$. To achieve a similar suppression for an atom at $\Delta_{\rm min}'\approx -4.5$, we choose the drive-atom detuning of $2\pi\times 66~\mathrm{MHz}$, where the atom emission is dominated by coherent scattering. Increasing the number of atoms would allow for a larger drive-atom detuning, thus further optimizing the intensity suppression. Nevertheless, this demonstrates that a similar effect can be observed for both a dielectric nanoparticle and a single atom. Therefore, we plot only the results obtained for a silica nanoparticle from now on, while noting that the same conclusions can be obtained for atoms. 

\section{Trapping potential} \label{sec:trapping}

Polarizable objects are regularly trapped in cavity standing wave lattices created by a strong cavity drive. In this section, we explore how the optical cavity modifies the trapping potential of a single object due to coherent scattering of the transverse drive. We note that cavity potentials generated from coherent scattering have been explored in detail for ultracold gases \cite{Ritsch_RMP}, but in cases where trapping due to transverse drive is negligible. In our platform, we assume that a single scatterer is initially trapped in a potential created by the transverse drive $\boldsymbol{\mathcal{E}}_{\rm tw}$ (term I in the Hamiltonian \eqref{eq.total}). As the object is positioned at a cavity antinode, the dispersive and coherent couplings to the cavity mode (terms II and V, respectively) yield two additional contributions to the total trapping potential. At this position, the electric-field curvature and the intensity profile are both quadratic in position along the cavity axis. Therefore, there is no linear optomechanical interaction with the optical cavity, such that the leading interaction term is quadratic in position.

To simplify the expressions for modified mechanical frequencies, we assume that the cavity waist is larger than the waist and the Rayleigh length of the drive laser ($W_c \gg W_t, z_R$); however, the full expressions for frequencies along all three directions of motion are provided in Appendix \ref{AppHamiltonian} and do not change the results. Under these realistic assumptions, we can write the total spring constant $m\Omega_y^2$ for the motion along the cavity ($y$) axis as a function of three contributions $\Omega_y^2 = \Omega_{y,\rm tw}^2 + \Omega_{y, \rm coh}^2+ \Omega_{y, \rm cav}^2$ with
\begin{eqnarray}
    \Omega_{y,\rm tw}^2&=&\frac{\alpha(2E_0)^2}{m}\frac{1}{\left(A_yW_t\right)^{2}},\nonumber\\
    \Omega_{y,\rm cav}^2 &=&4\frac{\alpha E_{0c}^2}{m}\vert\alpha_c\vert^2\frac{k_c^2}{2},\nonumber\\
    \Omega_{y,\rm coh}^2&=&4\frac{\alpha E_0E_{0c}}{m}\Re(\alpha_c)\left(\frac{k_c^2}{2}+\frac{1}{\left(A_yW_t\right)^{2}}\right).
    \label{eq.freqs}
\end{eqnarray}
The first and second contributions in Eq. \eqref{eq.freqs} stem from the intensity profiles of the drive and the tweezer-driven cavity fields and thus present the conventional potentials that would be obtained in a tweezer in free space and in a cavity driven through the mirror, respectively. On the other hand, the third term arises from the coherent coupling, which does not exist in the case of a cavity driven through the input mirrors, and presents a potential created by the cavity backaction. It depends on the real part of the coherent cavity amplitude
\begin{equation}
    \Re(\alpha_c)=\frac{\Omega_d\Delta'}{\left(\frac{\kappa'}{2}\right)^2+\Delta'^2}.
    \label{eq.realalpha}
\end{equation}
Therefore, the sign and magnitude of the total spring constant can be controlled by the drive-cavity detuning. In the limit of large detuning, the expression in Eq. \eqref{eq.realalpha} can be simplified to $\Re(\alpha_c)\approx \Omega_d/\Delta'$. Due to its dependence on $(\Delta')^{-1}$, the trapping potential through coherent coupling $\propto\Omega^2_{y,\rm coh}$ closely resembles that of an optical dipole trap for off-resonant atoms \cite{GrimmTraps}. This analogy is reinforced as the trapping potential is positive (negative) for red (blue) detuning.

The total frequency for both red- and blue-detuned drives, in units of the fundamental mechanical frequency $\Omega_{y,\rm tw}$ and for the system parameters assumed in Section \ref{sec:intensity} and the tweezer waist of $W_t=3~\mu\text{m}$, is presented in Fig. \ref{fig:freq}. For resonant cavities with high Purcell factors, the cavity trap can dominate over the tweezer as $\Omega_{y,\rm cav}/\Omega_{y,\rm tw}= S k_c W_t/\sqrt{2}$, which in this case results in an enhancement by a factor of $\sim 70$. For large detuning of any sign ($|\Delta'| > \kappa'$), the cavity potential $\Omega^2_{y,\rm cav}$ decreases as $(\Delta')^{-2}$, faster than the decrease of the coherent coupling. Therefore, the coherent interaction dominates the trapping potential in the intermediate detuning range, while for infinite detuning, the total mechanical frequency approaches the intrinsic frequency given by the external drive $\Omega_{y,\rm tw}$. For red detuning, the potential due to coherent interaction is positive and adds to the total trapping potential. On the other hand, coherent interaction always results in a negative spring constant for blue detuning. For the optimal blue detuning to suppress intensity at the object's position (red star in Figure \ref{fig:freq}), the object is still trapped with a mechanical frequency that is slightly higher than the intrinsic value of $\Omega_{y,\rm tw}$, similar to the case of meta-atoms \cite{Afridi2026}. The total trapping potential $\Omega_y^2$ becomes negative whenever $\Omega_{y, \rm coh}^2 > -(\Omega_{y,\rm tw}^2 + \Omega_{y, \rm cav}^2)$. In this case, the position variance would exponentially increase in time, thus leading to the squeezing of just the mechanical state, in contrast to the squeezing of hybrid optical and mechanical polaritons \cite{Kustura2022}. Mechanical squeezing in this regime will be investigated in a separate study. 

\section{Suppression of photon recoil heating} \label{sec:recoil}

\begin{figure*}[ht]
    \centering
    \includegraphics[width=\linewidth]{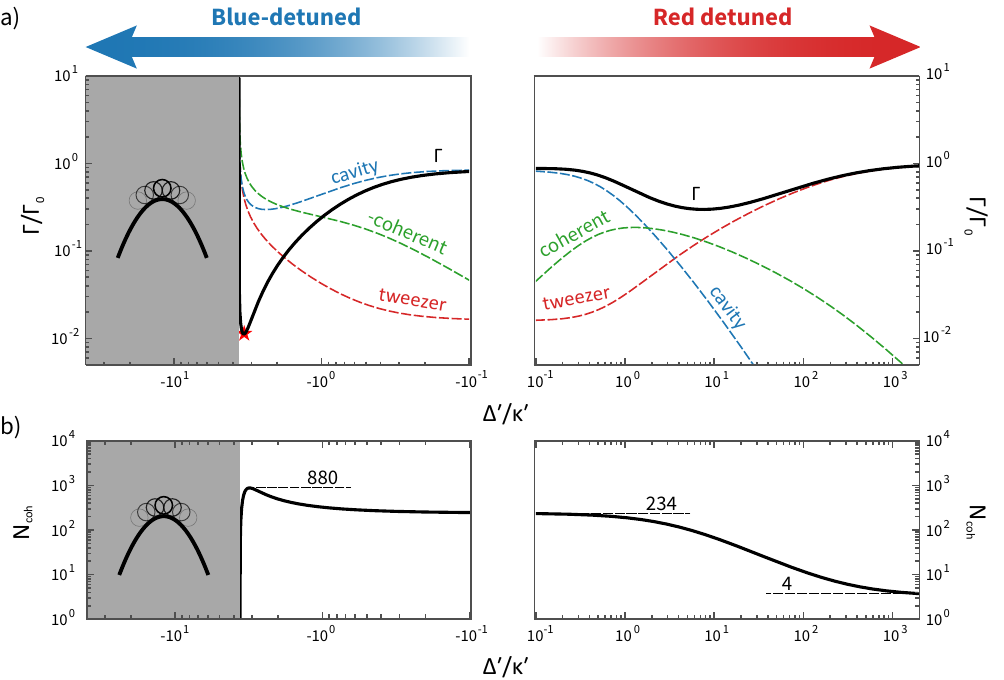}
    \caption{\textbf{Decoherence due to photon recoil off a silica nanoparticle.} (a) The recoil heating rate $\Gamma$ in units of the tweezer-induced recoil heating rate $\Gamma_0$ (solid black line) as a function of the blue (left) or red (right) drive-cavity detuning. On resonance, the recoil heating rate is dominated by the photon recoil of the cavity field (blue dashed line). For red detuning, the photon recoil heating decreases slightly in the intermediate regime where the interaction by coherent scattering (green dashed line) dominates. For blue detuning, the recoil heating rate is suppressed by around two orders of magnitude at a detuning of $\Delta'/\kappa'\sim -3$ (red star). At this optimal detuning, the particle still experiences a harmonic potential. (b) Number of coherent oscillations $N_{\rm coh}=\Omega_{y,\mathrm{tot}}/\Gamma_y$ as a function of the drive-cavity detuning. It acquires a maximum value of $\sim 880$ at the optimal detuning, an increase by more than two orders of magnitude in comparison to $4$ oscillations in absence of the optical cavity, obtained in the limit of very large red detuning.}
    \label{fig:recoil}
\end{figure*}

Decoherence of the object's wave packet in optical tweezers arises from inelastically scattered photons that carry information about the object's position. The resulting recoil heating rate depends on the light intensity and has been measured for an optically levitated nanoparticle in Ref. \cite{JainRecoil}. If a particle is held within an optical cavity, the largest kick, and thus the most information about the motion along the cavity axis, will be provided by the drive photons scattered into the cavity \cite{CarlosPRA}. For a resonant optical cavity around the object, the scattering rate and thus the decoherence rate are enhanced by the Purcell factor \cite{Vuletic2001}. However, as the drive-cavity detuning modifies the cavity-induced delay of the photons, as seen in the case of intensity suppression, the same photon can provide a second momentum kick with a different phase after a reflection off the cavity mirror. For a large blue drive-cavity detuning, this delay is approximately equal to $\pi$, which almost perfectly cancels the initial momentum kick (Appendix \ref{AppLangevin}).

To quantify the cavity-induced modification of the photon recoil heating, we explicitly trace out the free-space electromagnetic modes. This results in a dissipator of the form $-(\Gamma_y/2)[\hat{b}_y+\hat{b}_y^\dagger,[\hat{b}_y+\hat{b}_y^\dagger,\hat{\rho}]]$, where $\hat{\rho}$ is the mechanical density matrix and $\hat{b}_y$, $\hat{b}_y^\dagger$ are the annihilation and creation operators for the $y$ motion. For stable potentials ($\Omega_y^2>0$), the recoil heating due to elastic scattering can be written as
\begin{align}
    \Gamma_y &=\frac{\alpha^2 \vert E_0+\alpha_c^*E_{0c}\vert^2k_0^3}{15\pi\hbar\epsilon_0}2(k_c r_{0y})^2\nonumber
    %=\Gamma_{y0}\frac{I_{\rm tot}(\Delta')}{I_0},
    \\
    &=\Gamma_{y0}\frac{\Omega_{y,\rm tw}}{\Omega_{y}(\Delta')}\frac{I_{\rm tot}(\Delta')}{I_0}
    \label{eq:recoilheating}
\end{align}
where $\Gamma_{y0}$ is the free-space rate (i.e., the rate in the absence of the cavity), and the zero-point motion $r_{0y}=\sqrt{\hbar/2m\Omega_y}$ is defined with respect to the modified mechanical frequency $\Omega_y$. Consequently, the heating rate is modified both by the total intensity $I_{\rm tot}$ at the object's position and the modified mechanical frequency. The expression is ill-defined for unstable potentials ($\Omega_y^2<0$) as there is no confined potential on which we can define excitations; however, we can still calculate the rate of energy increase (Appendix \ref{AppRecoil}).

We plot the total recoil heating rate $\Gamma_y/\Gamma_{y0}$ as a function of the detuning $\Delta'/\kappa'$ in Figure \ref{fig:recoil}(a). Similar to the total mechanical frequency, Eq. \eqref{eq:recoilheating} can also be split into three heating contributions stemming from the tweezer (red dashed line), cavity (blue dashed line), and coherent coupling (green dashed line). As the coherent coupling is zero at the cavity resonance, the total intensity and the mechanical frequency are simultaneously strongly modified only by the dispersive interaction, yielding $\Gamma_y/\Gamma_{y0}\approx 1$. For large red and blue detuning, the recoil heating rate approaches the free-space rate $\Gamma_y/\Gamma_{y0}\to 1$. For an intermediate red detuned drive, the heating can be decreased by a factor of $3$ around $\Delta'/\kappa'\approx 7$, where the coherent interaction dominates over other contributions. For blue detuning, the negative heating rate contribution due to coherent interaction decreases the total photon recoil, yielding a minimum value of $\Gamma_y/\Gamma_{y0}\approx 10^{-2}$ at $\Delta'/\kappa'\approx -3$ (marked by red star). At the same time, the total potential is still harmonic with the effective mechanical frequency $\Omega_y\approx \Omega_{y,\rm tw}$. This is the main result of our work: the optical cavity acts like a ``black box" that hides the object from the environment while preserving the object's confinement in the harmonic potential. We note that the same results hold for other directions of motion (Appendix \ref{AppRecoil}). We further compare the recoil heating rate to the mechanical frequency in Figure \ref{fig:recoil}(b), which quantifies the number of coherent oscillations $N_{\rm coh}=\Omega_{y,\rm tot}/\Gamma_y$ before the motion heats by one phonon. Close to the optimal blue detuning, $N_{\rm coh}\approx 880$, which is an increase by a factor of $\sim 220$ compared to the object in an optical tweezer.

A significant source of decoherence of optically trapped dielectric nanoparticles arises from the emission of blackbody radiation at the internal particle temperature and the absorption of blackbody radiation from the environment. Due to the finite absorption of the tweezer light, the particle steady-state temperature can be significantly hotter than the environmental temperature, in the range of $700$ K to $1000$ K \cite{Hebestreit2018, DelicScience}. However, under conditions that minimize the light intensity at the particle position, the particle will also absorb fewer photons and won't heat up as much. We estimate that the internal temperature of particles with radii $r>120$ nm will equilibrate to the environmental temperature of approximately $300$ K (Appendix \ref{appBlackbody}).

\section{Cooling} \label{sec:cooling}

\begin{figure}[h!]
    \centering
    \includegraphics[width=\linewidth]{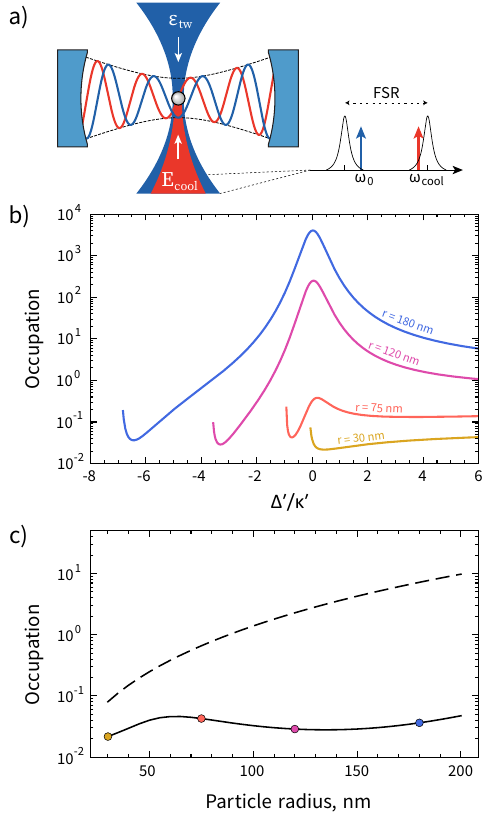}
    \caption{\textbf{Final occupation as a function of the detuning for various particles radii}. (a) A silica nanoparticle trapped in the counter-propagating field $\boldsymbol{\mathcal{E}}_{\mathrm{tw}}$ (blue) is additionally driven by a low-power, single-sided cooling field $\boldsymbol{E}_{\rm cool}$ (red). Inset: The trapping field is blue-detuned from a cavity resonance, while the cooling field is red-detuned from an adjacent longitudinal cavity resonance to optimize cooling. (b) Occupation as a function of the trapping field detuning from the cavity resonance for different particle radii in the dipole regime. As the particle radius increases, the optimal trap detuning $\Delta'$ moves further away from the cavity resonance. (c) Minimum occupation number as a function of the particle radius. Standard scheme with only a red-detuned single-sided tweezer (dashed line) yields occupations above $0.1$ phonons, and becomes limited by (ultra-)strong coupling for larger particle sizes. The photon-recoil-suppressed trap results in occupations smaller than $ 0.04$ phonons for all particle sizes (solid line).}
    \label{fig:cool}
\end{figure}

In Section \ref{sec:recoil}, we found the optimal conditions to suppress the recoil heating of an optically trapped object. In this section, we investigate how to exploit this effect by cooling the object's motion to lower occupation numbers than in conventional experiments. We model the standing-wave trap formed by counterpropagating beams with powers $P_{t}=2~\rm W$, focused to a waist of $W_{t}=3~\mu \rm m$, and detuned from the nearest cavity resonance by $\Delta'$. We chose this configuration as it allows an easier matching of waists from the counterpropagating lasers, but smaller waists would require smaller optical powers. The nanoparticle is assumed to be positioned precisely on the cavity axis. To cool the object's motion, we propose an additional transverse drive with a frequency close to the adjacent longitudinal cavity resonance at $\omega_{c}+\rm FSR$, with optical power $P_{\rm cool}$ focused to a waist of $W_{\rm cool}=W_{t}$ (Fig. \ref{fig:cool}(a)). The standing waves of two adjacent cavity resonances are phase-shifted by $\pi$ at the cavity waist; an object at a cavity antinode of one resonance will be at a cavity node of the adjacent resonance, which is the optimal position for cavity cooling \cite{Leibrandt2009, WindeyPRL, DelicPRL}. Since the object is trapped as described in Section \ref{sec:trapping}, the additional drive can be weak, as its main purpose is to cool rather than trap the object. Therefore, the maximum added photon recoil of the cooling drive of $\Gamma_{\rm cool}=2\pi\times 80\,\text{Hz}$ at $P_{cool}=42\,\text{mW}$ is smaller than the suppressed tweezer recoil of $\Gamma_y=2\pi\times 232 \,\text{Hz}$.

To estimate the phonon occupations of a trapped dielectric nanoparticle of radius $r$ in the proposed scheme, we perform a numerical calculation that tunes the cooling laser power $P_{\rm cool}$ and the detuning from the nearest cavity resonance $\Delta_{\rm cool} = \omega_c+\rm{FSR} - \omega_{\rm cool}$. We obtain the phonon occupation through an iterative numerical procedure in which we vary the trapping and cooling field detuning and powers, and particle sizes. We limit the cooling field power $P_{\rm cool}$ to an experimentally feasible range of $\rm[0.1\, mW, 10 \, W]$. Then, we scan the trap detuning $\Delta'$ in the vicinity of the cavity resonance and calculate the linear coupling rate $g_y$ and the effective mechanical frequency $\Omega_y$. If $g_c \geq 0.4 \, \Omega_y$, we discard the results obtained for the given $(P_{\rm cool}, \Delta')$ as the motion becomes unstable due to ultrastrong coupling \cite{DarePRR}. If $g_c < 0.4 \, \Omega_y$, the minimum occupation number is calculated exactly within an interval $\Delta_{\rm cool}-\rm{FSR}$ in the vicinity of the total mechanical frequency $\Omega_{y}$, where we expect the best cavity cooling. Finally, we obtain a dependence of the phonon occupation on the trap detuning $\Delta'$ for particles of variable radii $r$ (Fig. \ref{fig:cool}(b)). For different particle sizes, the minimum occupation shifts to larger negative detunings due to the larger polarizabilities and thus larger scattering rates into the optical cavity.

To clearly demonstrate that photon recoil suppression significantly improves cavity cooling performance, we compare this case to the standard single-mode configuration of cavity cooling by coherent scattering of the tweezer light \cite{DelicScience}. We set the cooling power $P_{\rm {cool}}$ to a value in the range $[50 \, \rm{mW}, 10\, W]$, which determines the maximum coupling rate $g_{y, \rm max}$ for the particle positioned on the cavity axis. Similarly to the previous procedure, we set an upper bound on the coupling rate given by $0.4 \Omega_y$. The minimum occupation number is then calculated for the optimal value of $\Delta_{\rm cool}$ \cite{Genes2008}. Lower occupations are consistently achieved for our scheme, where the effect is more prominent for larger particles, as the single-mode cooling scheme is limited by the maximum coupling rate in the ultrastrong coupling regime (Figure \ref{fig:cool}(c)). Nevertheless, the minimum achievable occupation of $0.02$ to $0.04$ phonons is more than an order of magnitude lower than previous demonstrations of cavity or feedback ground-state cooling of translational degrees of freedom \cite{DelicScience, Magrini, Tebbenjohanns}.

\section{Conclusion}

We theoretically explored the novel effects arising from a transverse drive of a polarizable object placed at a cavity antinode (intensity maximum) of an empty optical cavity. We showed that three important effects arise from coherent scattering into the cavity: (i) the optical cavity collects the coherently scattered light and applies a phase shift, such that the total intensity at the object's position can be strongly suppressed for a particular blue drive-cavity detuning; (ii) similarly, the sign and magnitude of the total trapping potential can be controlled, which, in an extreme case, realizes a genuine inverted harmonic potential for the object's motion;  (iii) as a direct consequence of the suppressed intensity at the object's position and suppressed coupling to the cavity, photon recoil heating of the object can be decreased by about two orders of magnitude in existing optical cavities. Nevertheless, the object remains trapped in a harmonic potential. We propose to demonstrate these effects by showing ground-state cooling to significantly lower occupations than in a standard configuration. We note that these results hold for any polarizable object: a sub-wavelength dielectric solid-state particle or an atom driven off-resonance. Altogether, our scheme alleviates issues of photon recoil and other heating mechanisms induced by optical traps and promises interesting control techniques that are (so far) unavailable in electric and magnetic traps. Extensions to our work could investigate the object dynamics in the inverted harmonic potential and the influence of the optical cavity on other degrees of freedom, such as librational motion \cite{Dania2025, Troyer2026}.

\section*{Acknowledgments}
We thank Katja Kustura and Oriol Romero-Isart for valuable insights at the early stages of this project, and acknowledge discussions with Vladan Vuleti\' c, Markus Greiner, Markus Aspelmeyer, and Nikolai Kiesel. This research was funded in whole or in part by the Austrian Science Fund (FWF) projects 10.55776/STA175 and 10.55776/PIN3404324. For the purpose of Open Access, the author has applied a CC BY public copyright license to any Author Accepted Manuscript (AAM) version arising from this submission. This project has received funding from the European Research Council (ERC) under the European Union's Horizon 2020 research and innovation programme (Grant Agreements No. 951234 Q-Xtreme and No. 101219400). U.D. acknowledges the support by the ESQ Discovery Grant "Ultrastrong cavity optomechanics" of the Austrian Academy of Sciences.

\renewcommand{\thefigure}{\thesection\arabic{figure}}
\renewcommand{\theequation}{\thesection\arabic{equation}}
%\onecolumngrid
\appendix
%\newpage
\makeatletter
\renewcommand*{\@biblabel}[1]{\hfill#1.}
\makeatother

\setcounter{figure}{0}
\setcounter{equation}{0}

\section{Derivation of Hamiltonian and recoil heating}\label{AppHamiltonian}

In this Appendix, we derive the system dynamics. First, we describe the system and fundamental Hamiltonian and dissipative dynamics in Sec.~\ref{Appsystem}. Then, in Sec.~\ref{Applinearize}, we describe the linearization of the dynamics. Using the linearized master equation, we compute the recoil heating master equation in Sec. \ref{AppRecoil} and provide the recoil heating rates. Finally, in Sec.~\ref{AppLangevin}, we provide a Langevin equation-based description of recoil heating and physically explain the cancellation of the recoil heating rate as destructive interference between different scattering processes.

\subsection{System}\label{Appsystem}

We consider a polarizable subwavelength object with polarizability $\alpha$ and mass $m$ trapped by an optical beam within a single-mode optical cavity. The Hamiltonian reads
\begin{equation}\label{Htot}
    \hat{H}=\frac{\hat{\mathbf{P}}^2}{2m}+\hat{H}_c+\hat{H}_{\rm free}-\frac{\alpha}{2}\hat{\mathbf{E}}_{\rm tot}^2(\hat{\mathbf{R}}),
\end{equation}
with $\hat{\mathbf{R}}=\{\hat{R}_x,\hat{R}_y,\hat{R}_z\}$ and $\hat{\mathbf{P}}$ the center-of-mass position and momentum vector operators of the particle, $\hat{H}_c=\hbar\omega_c\hat{a}^\dagger\hat{a}$ the cavity Hamiltonian, with $\omega_c$ the cavity mode frequency and $\hat{a}$ its bosonic ladder operators, and 
\begin{equation}
    \hat{H}_{\rm free}=\int d\mathbf{k}\sum_{\boldsymbol{\varepsilon}_\mathbf{k}}\hbar \omega_{k}\hat{a}^\dagger_{\allK}\hat{a}_{\allK}
\end{equation}
the Hamiltonian of the free-space modes, i.e., all the electromagnetic modes not confined within the cavity. We assume this continuum of modes can be approximated by the Maxwell eigenmodes in free space, a good approximation for state-of-the-art cavities~\cite{Lednev}. These modes can thus be labeled by a wavevector $\mathbf{k}$ and polarization vector $\polK$, and by a mode frequency $\omega_{k}=c k$. The last term in Eq.~\eqref{Htot} represents the optomechanical interaction mediated by the total electric field
\begin{equation}\label{Etot}
    \hat{\mathbf{E}}_{\rm tot}(\mathbf{r},t) = \boldsymbol{\mathcal{E}}_{\rm tw}(\mathbf{r},t)+\hat{\mathbf{E}}_{\rm cav}(\mathbf{r})+\hat{\mathbf{E}}_{\rm free}(\mathbf{r}),
\end{equation}
which has three components. First, the classical electric field of the standing-wave optical tweezer, which is polarized along the $x$ axis, propagates along the $z$ axis, and has optical frequency $\omega_0=ck_0=2\pi c/\lambda_0$, i.e.,  
$\boldsymbol{\mathcal{E}}_{\rm tw}(\mathbf{r},t) = \mathbf{e}_x E_t(\mathbf{r})\cos(\omega_0 t)$ with a Gaussian mode function
%$\boldsymbol{\mathcal{E}}_{\rm tw}(\mathbf{r},t) = \mathbf{e}_x E_t(\mathbf{r})
%(\mathbf{e}_xE_t(\mathbf{r})\exp(-i\omega_0 t) + \text{c.c.})/2$. We assume the spatial field profile corresponds to a standing-wave Gaussian beam with a maximum at the focus, which we choose as our origin of coordinates:
\begin{multline}\label{Etweezer}
    E_t(\mathbf{r}) =2E_0\frac{W_t}{W(z)}\cos(k_0z + \phi_t(\mathbf{r}))\\\times e^{-x^2/(A_xW(z))^2}e^{-y^2/(A_yW(z))^2}.
\end{multline}
Here $W(z)\equiv W_t\sqrt{1+(z/z_R)^2}$ with $W_t$ the waist at the focus, $z_R=\pi W_t^2/\lambda_0$ is the Rayleigh range, and $A_{x,y}$ are the beam asymmetry parameters~\cite{CarlosPRA}. The electric field amplitude of each of the counter-propagating beams reads $E_0=\sqrt{4 P_t/(\pi\epsilon_0 c A_x A_y W_t^2)}$ with $P_t$ the power of each beam, and the Gouy phase is given by
\begin{equation}
       \phi_t(\mathbf{r}) = -\arctan(z/z_R)+\frac{k_0 z}{2}\frac{x^2+y^2}{z^2+z_R^2}.
\end{equation}
Note that the phases of the two counterpropagating beams are chosen such that the tweezer focus -- which we define as our origin of coordinates -- coincides with an intensity maximum of the standing wave.

The second term in Eq.~\eqref{Etot} is the cavity electric field operator. The cavity lies along the $y$ axis and has mode frequency $\omega_c=ck_c$, waist $W_c$,  length $L_c$, and loss rate $\kappa$. We assume that the cavity has an intensity antinode at its center, and that such a center lies at the origin of coordinates (tweezer focus). Within these approximations, the electric field can be written as
$\hat{\mathbf{E}}_{\rm cav}(\mathbf{r}) = \mathbf{e}_x\left[E_{c}(\mathbf{r})\hat{a} +\text{H.c.}\right]$ with 
\begin{equation}\label{cavityprofile}
E_{\rm cav}(\mathbf{r})= E_{0c}
        e^{-(x^2+z^2)/W_c^2}\cos(k_cy) \in \mathbb{R},
\end{equation}
and a zero-point amplitude $E_{0c}\equiv\sqrt{\hbar\omega_c/(2\epsilon_0 V_c)}$, where $V_c = \pi W_c^2 L_c/4$ is the mode volume. Equation~\eqref{cavityprofile} is valid provided that the particle motion is restricted to amplitudes much smaller than the Rayleigh range of the cavity, $y_R = \pi W_c^2/\lambda_c$, a condition that is always fulfilled under the more stringent Lamb-Dicke approximation discussed below. Finally, the third term in Eq.~\eqref{Etot} is the free-space electric field given by
\begin{equation}
       \hat{\mathbf{E}}_{\rm free}(\mathbf{r}) =\int d\mathbf{k}\sum_{\boldsymbol{\varepsilon}_\mathbf{k}} E_{0\allK}e^{i\mathbf{k}\mathbf{r}}\polK\hat{a}_{\mathbf{k}\polK}+\text{H.c.}
   \end{equation}
   with $E_{0\allK}\equiv\sqrt{\hbar\omega_k/(2\epsilon_0(2\pi)^3)}$ and $\omega_k\equiv ck$.

   The quantum state of the compound system formed by center-of-mass motion, cavity mode, and free-space modes is given by the density matrix $\hat\rho_{\rm tot}$, which obeys the master equation
   \begin{equation}
       \dot{\hat\rho}_{\rm tot}=-\frac{i}{\hbar}\left[\hat{H},\hat\rho_{\rm tot}\right]+\kappa\mathcal{L}_{\hat{a}\hat{a}^\dagger}[\hat\rho_{\rm tot}].
   \end{equation}
   The coherent evolution is governed by the Hamiltonian in Eq.~\eqref{Htot}. The second term describes the cavity losses through the Lindblad superoperator $\mathcal{L}_{\hat{A}\hat{B}}[\hat\rho_{\rm tot}]\equiv \hat{A} \hat\rho_{\rm tot}\hat{B}-(\hat{B}\hat{A}\hat\rho_{\rm tot}+\hat\rho_{\rm tot}\hat{B}\hat{A})/2$. In the above expression, we have neglected motional dissipation due to collisions with surrounding gas molecules, assuming ultra-high vacuum conditions, but including it is straightforward.

   \subsection{Linearized Hamiltonian}\label{Applinearize}

Following Ref.~\cite{CarlosPRA}, we take the following steps: (i) we introduce the expression of the tweezer, cavity, and free electric fields into the Hamiltonian Eq.~\eqref{Htot}, obtaining the six terms shown in Eq.~\eqref{Hint} in the main text. (ii) We neglect the term $\propto \hat{\mathbf{E}}^2_{\rm free}(\hat{\mathbf{R}})$, which represents motional heating effects due to scattering of surrounding thermal photons and can be shown to be negligible compared to recoil and thermal emission/absorption heating rates~\cite{PinoQST2018}, especially in sub-wavelength particles \cite{PflanzerPRA2012,MaurerMiePRA}. (iii) We apply a unitary transformation
\begin{equation}
    \hat{U}(t) =\exp\left[i\omega_0 t\left(\hat{a}^\dagger\hat a+\int d\mathbf{k}\sum_{\boldsymbol{\varepsilon}_\mathbf{k}}\hat a_{\allK}^\dagger \hat a_{\allK}\right)\right],
\end{equation}
which transforms into a frame where the electromagnetic modes rotate at the tweezer frequency. (iv) We perform a rotating wave approximation by neglecting rapidly oscillating terms at frequencies $\pm\omega_0,\pm(\omega_c+\omega_0)$, and $\pm(\omega_{k}+\omega_0). $ (v) We expand all functions of $\hat{\mathbf{R}}$ around the equilibrium position $\mathbf{R}_{\rm eq}=0$ \footnote{The fact that the equilibrium position lies at the tweezer focus can be inferred by the inversion symmetry of the tweezer and cavity field mode functions with respect to the origin, which cannot result in a net constant radiation pressure force in any preferential direction. Alternatively, it can be mathematically proven by adding a displacement $\hat{\mathbf{R}}\to \hat{\mathbf{R}}+\mathbf{R}_0$ to the transformation Eq.~\eqref{disptrafo} and determining the position $\mathbf{R}_0$ for which all constant forces vanish, namely $\mathbf{R}_0=0$.} up to second order in position operators. This Lamb-Dicke approximation is valid in the regime $k_0^2\langle \hat{R}_j^2\rangle \ll 1, \vert E_0/(E_{0c}\text{Re}[\alpha_c])\vert$ with $\alpha_c$ defined below. The resulting Hamiltonian reads, after neglecting irrelevant constants, 
\begin{widetext}
\begin{multline}\label{HLambDicke}
    \hat{H} \approx
    \frac{\hat{\mathbf{P}}^2}{2m}+\hbar\Delta'\hat{a}^\dagger\hat{a}+ \int d\mathbf{k}\sum_{\boldsymbol{\varepsilon}_\mathbf{k}}\hbar \Delta_{k}\hat{a}^\dagger_{\allK}\hat{a}_{\allK} - \hbar \Omega_d\left(\hat{a}^\dagger+\hat a\right)
    \\-\frac{\alpha}{2} \hat{\mathbf{R}}\cdot\left(\frac{1}{4}\nabla\nabla \vert E_t(\mathbf{r})\vert^2+\left(\hat{a}^\dagger\hat a+\frac{1}{2}\right)\nabla\nabla \vert E_c(\mathbf{r})\vert^2+\frac{1}{2}\nabla\nabla[E_t^*(\mathbf{r})E_{c}(\mathbf{r})\hat{a}+\text{H.c.}]\right)_{\mathbf{r}=0}\cdot \hat{\mathbf{R}}
    \\
    -\alpha\int d\mathbf{k}\sum_{\polK}\left\lbrace\hat{O}_{\allK}\left[\left(1+i\mathbf{k}\hat{\mathbf{R}}-\frac{1}{2}\hat{\mathbf{R}}\cdot(\mathbf{k}\otimes \mathbf{k})\cdot\hat{\mathbf{R}}\right)\left(E_0+E_{0c}\hat{a}^\dagger\right)+\frac{1}{2}\hat{\mathbf{R}}\cdot\left(\nabla\nabla\left(\frac{E_t(\mathbf{r})}{2}+E_c(\mathbf{r})\hat{a}^\dagger\right)\right)_{\mathbf{r}=0}\cdot\hat{\mathbf{R}}\right]
    +\text{H.c.}\right\rbrace
\end{multline}
\end{widetext}
where we define $\Delta_k\equiv\omega_k-\omega_0$, the shifted cavity detuning $\Delta'\equiv \Delta-U_0$ with $\Delta=\omega_c-\omega_0$ and $U_0=\alpha E_{0c}^2/\hbar$, the driving rate $\Omega_d\equiv-\alpha E_0 E_{0c}/\hbar$, the compound free-space operator $\hat{O}_{\allK}\equiv E_{0\allK}(\polK\cdot\mathbf{e}_x)\hat{a}_{\allK}$, and where $\nabla\nabla f(\mathbf{r})$ denotes the Hessian matrix of $f(\mathbf{r})$.
In deriving the above Hamiltonian, we have made use of the inversion symmetry of the field mode functions $E_t(\mathbf{r})=E_t(-\mathbf{r})$ and $E_{\rm cav}(\mathbf{r})=E_{\rm cav}(-\mathbf{r})$. The first line of Eq.~\eqref{HLambDicke} contains the free Hamiltonians of center of mass, cavity (including the dispersive frequency shift caused by the dielectric particle), and free-space modes, plus a driving of the cavity at rate $\Omega_d$ due to the scattering of tweezer photons off the nanoparticle. The second line contains the terms quadratic in position operators that will yield the three contributions to the mechanical frequency discussed below. The last term contains all the effects related to the free electromagnetic field.

In the Hamiltonian Eq.~\eqref{HLambDicke}, both the cavity and the free-space electromagnetic modes are driven due to Rayleigh scattering of tweezer photons. We eliminate these drives by applying a displacement unitary transformation to the electromagnetic modes,
\begin{equation}\label{disptrafo}
    \hat{a}\to \hat{a}+\alpha_c \hspace{0.3cm} ; \hspace{0.3cm} \hat{a}_{\allK} \to \hat{a}_{\allK}+\alpha_{\allK}.
\end{equation}
The constants $\alpha_c$ and $\alpha_{\allK}$ are chosen as the classical amplitudes of their respective modes, i.e.,
\begin{equation}\label{alphac}
    \alpha_c = - \frac{\Omega_d+\mu E_0/\hbar}{\Delta'+\mu E_{0c}\hbar^{-1}-i\kappa/2} \approx -\frac{\Omega_d}{\Delta'-i\kappa/2},
\end{equation}
and
\begin{equation}
    \alpha_{\allK}=\frac{\alpha E_{0\allK}}{\hbar} (\polK\cdot\mathbf{e}_x)(E_0+\alpha_c^* E_{0c})\mathcal{P}\frac{1}{\Delta_{\allK}},
\end{equation}
with $\mathcal{P}$ indicating the Cauchy principal value. In the above expressions, we define the dipole moment $\mu$ associated with corrections of the cavity occupation induced by coupling to free-space modes,
\begin{equation}
    \mu\equiv \epsilon_0 \frac{8}{3}\left(\frac{\epsilon-1}{\epsilon+2}\right)^2 E_{0c} (k_0 R^2)^3 \mathcal{P}\int_0^{K_c/k_0}dx\frac{x^3}{x-1},
\end{equation}
 with $K_c\approx 0.1 /R$ a high-energy cutoff associated to the breakdown of the point-dipole approximation \cite{CarlosPRA}. For the parameters in this manuscript $\mu E_{0c}/\hbar \approx 2\pi\times 0.2 $ Hz and $\mu E_0/\hbar \approx 10^{-6} \Omega_d$, so all these terms can be safely neglected. After the displacement transformation, we linearize the Hamiltonian under the assumption $\vert\alpha_c\vert \gg 1$ and neglect constant terms. The resulting Hamiltonian reads
 \begin{equation}\label{Hfinal}
     \hat{H} = \hat{H}_0 + \hat{H}_{\rm trap}+\hat{V}_{\rm free},
 \end{equation}
 with a free Hamiltonian
 \begin{equation}
     \hat{H}_0 = \frac{\hat{\mathbf{P}}^2}{2m}+\hbar\Delta'\hat{a}^\dagger\hat{a}+ \int d\mathbf{k}\sum_{\boldsymbol{\varepsilon}_\mathbf{k}}\hbar \Delta_{k}\hat{a}^\dagger_{\allK}\hat{a}_{\allK},
     \end{equation}
a trapping Hamiltonian
\begin{equation}\label{Htrapgeneral}
    \hat{H}_{\rm trap} = -\frac{\alpha}{2}\hat{\mathbf{R}}\cdot\nabla\nabla\left\vert \frac{E_t(\mathbf{r})}{2}+\alpha_c E_c(\mathbf{r})\right\vert^2_{\mathbf{r}=0}\cdot \hat{\mathbf{R}},
\end{equation}
and an interaction with free-space modes given by
\begin{multline}
    \hat{V}_{\rm free} = -\alpha\int d\mathbf{k}\sum_{\polK}E_{0\allK}(\polK\cdot\mathbf{e}_x)\\ \times \left(\hat{a}_{\allK} \hat{S}_{\allK}+\text{H.c.}\right)
\end{multline}
where we define the collective system jump operator
\begin{equation}
    \hat{S}_{\allK} \equiv E_{0c}\hat{a}^\dagger + (E_0+\alpha_c^*E_{0c})i\mathbf{k}\cdot\hat{\mathbf{R}}.
\end{equation}
The above expressions have been simplified, making use of the reality of $E_t(\mathbf{r})$ and $E_c(\mathbf{r})$.

Introducing the expressions for the modal fields, Eqs.~\eqref{Etweezer} and \eqref{cavityprofile}, into the trapping Hamiltonian Eq.~\eqref{Htrapgeneral} we find that it takes a diagonal form, 
\begin{equation}
    \hat{H}_{\rm trap} = \frac{1}{2}m\sum_{j=x,y,z}\Omega_j^2\hat{R}_j^2.
\end{equation}
The mechanical frequencies are given by the sum of three contributions,
\begin{equation}
    \Omega_j^2 = \Omega_{j,\rm tw}^2+ \Omega_{j, \rm cav}^2 + \Omega_{j, \rm coh}^2
\end{equation}
with a tweezer contribution
\begin{equation}
    \left[
    \begin{array}{c}
         \Omega_{x,\rm tw}^2  \\
         \Omega_{y,\rm tw}^2 \\
         \Omega_{z,\rm tw}^2
    \end{array}
    \right]=\frac{\alpha(2E_0)^2}{m}\left[
    \begin{array}{c}
         (A_xW_t)^{-2}  \\
         (A_yW_t)^{-2}  \\
         (2z_R^2)^{-1}(1+A^2)
    \end{array}
    \right],
\end{equation}
a cavity contribution
\begin{equation}
    \left[
    \begin{array}{c}
         \Omega_{x,\rm cav}^2  \\
         \Omega_{y,\rm cav}^2 \\
         \Omega_{z,\rm cav}^2
    \end{array}
    \right]=4\frac{\alpha E_{0c}^2}{m}\vert\alpha_c\vert^2\left[
    \begin{array}{c}
         (W_c)^{-2}  \\
         k_c^2/2  \\
         (W_c)^{-2} 
    \end{array}
    \right],
\end{equation}
%%%%%%%%%%%%%%%
and a coherent scattering contribution
\begin{multline}
    \left[
    \begin{array}{c}
         \Omega_{x,\rm coh}^2  \\
         \Omega_{y,\rm coh}^2 \\
         \Omega_{z,\rm coh}^2
    \end{array}
    \right]=\frac{\alpha(2E_0)E_{0c}}{m}2\Re(\alpha_c)\\
\times    \left[
    \begin{array}{c}
         (A_xW_t)^{-2} +W_c^{-2} \\
         k_c^2/2+(A_yW_t)^{-2}  \\
         (2z_R^2)^{-1}(1+A^2)+W_c^{-2}
    \end{array}
    \right],
\end{multline}
%%%%%%%%%%%%%%%%%%%
and with $A\equiv k_0 z_R-1$.

\subsection{Recoil heating}\label{AppRecoil}

The dissipation induced by the free-space modes can be derived by tracing out these modes under a Born-Markov approximation~\cite{CarlosPRA}. Let us assume that the mechanical system is dynamically stable, i.e., $\Omega_j^2>0$. Then we can define normalized quadratures and ladder operators for the center  of mass motion,
\begin{equation}
    \hat{R}_j\equiv r_{0j}\hat{q}_j\equiv r_{0j}\left(\hat{b}_j^\dagger+\hat{b}_j\right),
\end{equation}
and
\begin{equation}
    \hat{P}_j\equiv p_{0j}\hat{p}_j\equiv p_{0j}i\left(\hat{b}_j^\dagger-\hat{b}_j\right),
\end{equation}
with the zero-point position and momenta $ r_{0j}=p_{0j}/m\Omega_j\equiv\sqrt{\hbar/(2m\Omega_j)}$. After tracing out the free field, the master equation for the reduced density matrix of the system formed by cavity and center-of-mass motion, $\hat\rho$, reads
\begin{multline}
    \dot{\hat\rho}=-\frac{i}{\hbar}\left[\hbar\Omega_j\hat b_j^\dagger \hat b_j + \hbar\Delta\hat a^\dagger\hat a,\hat\rho\right] \\+\kappa'\mathcal{L}_{\hat{a}\hat{a}^\dagger}[\hat\rho]-\sum_j\frac{\Gamma_j}{2}\left[\hat{q}_j,\left[\hat{q}_j,\hat\rho\right]\right].
\end{multline}
This equation includes a correction to the cavity linewidth,
\begin{equation}
    \kappa'=\kappa+\kappa_{\rm scatt}=\kappa+\frac{\alpha^2E_{0c}^2k_c^2}{3\pi\hbar\epsilon_0},
\end{equation}
which is of order of $\delta \kappa\approx 2\pi\times 1$ kHz for the parameters of this work, and a recoil heating term with rate 
\begin{equation}
    \Gamma_j\equiv\frac{\alpha^2 k_0^5}{15 \pi \hbar\epsilon_0} \vert E_0+\alpha_cE_{0c}\vert^2r_{0j}^2 (2-\delta_{jx}).
\end{equation}
We have neglected in the above master equation the mechanical and cavity frequency renormalizations
\begin{equation}
    \delta\Omega_j = \frac{\Gamma_j}{2\pi}\mathcal{P}\int_0^{K_c/k_0}dx\frac{x^5}{x-1},
\end{equation}
\begin{equation}
    \delta \omega_c = \frac{\delta\kappa}{2\pi}\mathcal{P}\int_0^{K_c/k_0}dx\frac{x^3}{x-1},
\end{equation}
since they are negligible for the parameters used in this work ($\delta\Omega_j\lesssim 10^{-5}\Gamma_j$ and $\delta\omega_c\lesssim 10^{-3}\delta\kappa$). 

Note that the cavity is fully decoupled from the motion, so we can consider the dynamics of its reduced density matrix $\hat\rho_m$ only.
We remark that if the trapping potential is unstable $(\Omega_j^2<0)$, the above master equation can be generalized, at least at short times, as
\begin{multline}
    \dot{\hat\rho}=-\frac{i}{\hbar}\sum_j\left[ (\hat{P}_j^2/2m)-m\vert\Omega_j^2\vert\hat{R}_j^2/2,\hat\rho_m\right] \\-\sum_j\frac{\Lambda_j}{2}\left[\hat{R}_j,\left[\hat{R}_j,\hat\rho\right]\right],
\end{multline}
where $\Lambda_j=\alpha^2 k_0^5\vert E_0+\alpha_cE_{0c}\vert^2r_{0j}^2 (2-\delta_{jx}/(15 \pi \hbar\epsilon_0)$ is the localization parameter.

\subsection{Langevin interpretation of recoil suppression}\label{AppLangevin}

We can gain further insight into the recoil heating by casting it as a Langevin force. Since we showed in the previous section that the cavity does not couple -- either directly or through the free-space modes -- to the center-of-mass motion, we can remove it from the Hamiltonian Eq.~\eqref{Hfinal} and use as a starting point the simplified Hamiltonian
\begin{multline}
    \hat{H}_s = \sum_j\left(\frac{\hat{P}_j^2}{2m} + \frac{m \Omega_j^2}{2}\hat{R}_j^2 \right)
    + \int d\mathbf{k}\sum_{\boldsymbol{\varepsilon}_\mathbf{k}}\hbar \Delta_{k}\hat{a}^\dagger_{\allK}\hat{a}_{\allK}
    \\
   + \hbar\sum_j \int d\mathbf{k}\sum_{\polK}\left( G_{j\allK}\hat{a}_{\allK}\hat{R}_j+\text{H.c.}\right)
\end{multline}
where we have defined
\begin{equation}\label{GdefLangevin}
    G_{j\allK}\equiv -\frac{\alpha}{\hbar} E_{0\allK}(\polK\cdot\mathbf{e}_x) i k_j (E_0+\alpha_c^*E_{0c})
    .
\end{equation}

The Heisenberg equations of motion for the free-space and motional operators are
\begin{equation}
    \frac{d\hat{a}_{\allK}}{dt}=-i\Delta_{\allK}-i\sum_j G_{j\allK}^*\hat{R}_j,
\end{equation}
\begin{equation}
    \frac{d\hat{R}_j}{dt}= \hat{P}_j/m,
\end{equation}
\begin{equation}\label{LangevinP}
    \frac{d\hat{P}_j}{dt} = -m\Omega_j^2\hat{R}_j-\hbar\sum_{\allK}\left(G_{j\allK}\hat{a}_{\allK}+\text{H.c.}\right).
\end{equation}

We formally solve the first equation as
\begin{multline}
    \hat{a}_{\allK}(t)=
    \hat{a}_{\allK}(0)e^{-i\Delta_{\allK}t}\\-i\sum_jG_{j\allK}^*\int_0^t dse^{-i\Delta_{\allK}(t-s)}\hat{R}_j(s),
\end{multline}
and introduce this result into Eq.~\eqref{LangevinP} to obtain
\begin{multline}\label{Langevin1}
    \frac{d}{dt}\hat{P}_j=-m\Omega_j^2\hat{R_j} + \hat{f}_j(t)-2\hbar\int_0^t ds \sum_l\hat{R}_l(s)
    \\
    \times\text{Im}\int d\mathbf{k}\sum_{\polK}G_{j\allK}G^*_{l\allK}e^{-i\Delta_{\allK}(t-s)},
\end{multline}
with a stochastic force term given by
\begin{equation}
    \hat{f}_j(t)\equiv - \hbar\int d\mathbf{k}\sum_{\polK} G_{j\allK}\hat{a}_{\allK}(0)e^{-i\Delta_\kappa t} + \text{H.c.}
\end{equation}
The second line in Eq.~\eqref{Langevin1} can be computed under a Born-Markov approximation, i.e., assuming the functions $k^2G_{j\allK}G^*_{l\allK}$ evolve slowly around $\omega_k=\omega_0$. Then,
\begin{multline}
    \int d\mathbf{k}\sum_{\polK}G_{j\allK}G^*_{l\allK}e^{-i\Delta_{\allK}(t-s)} \approx \\ \approx2\pi\delta(t-s)\int d\mathbf{k}\sum_{\polK}\delta(\Delta_{\allK})G_{j\allK}G^*_{l\allK} \propto \delta_{jl}
\end{multline}
where in the last step we have explicitly performed the integral. The above result shows that the second line in Eq.~\eqref{Langevin1} vanishes, reducing this equation to
\begin{multline}\label{Plangevinfinal}
    \frac{d}{dt}\hat{P}_j=-m\Omega_j^2\hat{R}_j + \hat{f}_j(t)
    \\
    = -m\Omega_j^2\hat{R}_j + \hat{F}_j(t)(E_0+\alpha_c^* E_{0c})
    .
\end{multline}
In the last step above, we have introduced the coupling rate Eq.~\eqref{GdefLangevin} and defined the stochastic operator
\begin{multline}
    \hat{F}_j(t) \equiv  \alpha\int d\mathbf{k}\sum_{\polK} E_{0\allK}
    \\\times (\polK\cdot\mathbf{e}_x) i k_j\hat{a}_{\allK}(0)e^{-i\Delta_\kappa t} + \text{H.c.}
\end{multline}

The Langevin force in Eq.~\eqref{Plangevinfinal} contains two contributions stemming from the two types of scattering processes that lead to population of the free-space modes. Specifically, the term $\propto E_0$ stems from direct scattering of tweezer photons into free space, whereas the term $\propto \alpha_c^*E_{0c}$ stems from scattering of cavity photons off the nanoparticle into free-space modes. These terms can cancel each other for the right choice of parameters, resulting in a suppression of the stochastic force due to the destructive interference between the two scattering processes. Specifically, using Eq.~\eqref{alphac} for the cavity amplitude along with the definition of $\Omega_d$ we can write
\begin{multline}
    (E_0+\alpha_c^* E_{0c}) = 
    \\
    =E_0\left(1+\frac{\alpha}{\hbar}\frac{E_{0c}^2}{\sqrt{\Delta'^2+(\kappa/2)^2}}e^{i(\pi/2-\arctan[2\Delta'/\kappa])}\right).
\end{multline}
From the above expression, we can derive the conditions for cancellation of the recoil heating,
\begin{equation}
    \Delta' \approx -\frac{\hbar}{\alpha}E_{0c}^2 \hspace{0.3cm} ; \hspace{0.3cm} \vert \Delta'\vert \gg \kappa.
\end{equation}

\section{Decoherence due to blackbody radiation}\label{appBlackbody}

Emission of blackbody photons from the particle will result in motional decoherence. To estimate the associated decoherence rate, we first calculate the internal temperature of the nanoparticle using fluctuation electrodynamics~\cite{MessinaPRB2013}.
 Assuming quasi-equilibrium~\cite{RubioLopezPRB18}, the internal temperature of the nanoparticle obeys the equation
\begin{equation}
    \rho V C \frac{dT}{dt} = \left\langle  \frac{d \mathbf{p}(t)}{dt}\cdot \mathbf{E}(0,t)  \right\rangle,
\end{equation}
with $\rho$ the mass density, $V$ its volume, $C$ the specific heat (units J$/$(kg K)), $\mathbf{p}$ and $\mathbf{E}$ the self-consistent dipole moment and the electric field at the position of the particle, respectively. We define the Fourier transform as
\begin{equation}
    f(t) \equiv \int_{-\infty}^{\infty}\frac{d\omega}{2\pi}f(t) e^{-i\omega t},
\end{equation}
which allows us to write
\begin{multline}\label{eqFourierpE}
    \left\langle  \frac{d \mathbf{p}(t)}{dt}\cdot \mathbf{E}(0,t)  \right\rangle = 2\int_0^\infty\frac{d\omega}{2\pi}\int_0^\infty\frac{d\omega'}{2\pi} \omega \text{Im}\Big[
    \\
    e^{-i(\omega-\omega')t}\langle\mathbf{p}(\omega)\mathbf{E}^\dagger(\omega')\rangle
    +
    e^{-i(\omega+\omega')t}\langle\mathbf{p}(\omega)\mathbf{E}(\omega')\rangle
    \Big].
\end{multline}

The dipole and electric fields in the frequency domain read
\begin{equation}\label{pomega}
    \mathbf{p}(\omega) = \mathbf{p}_{\rm fl}(\omega) + \alpha(\omega) \mathbf{E}_b(\omega),
\end{equation}
with $\alpha(\omega)$ the frequency-dependent polarisability,
and
\begin{equation}\label{Eomega}
    \mathbf{E}(\omega) = \frac{k^2}{\epsilon_0}\overline{G}(\omega)\mathbf{p}_{\rm fl} + \left(1+\frac{k^2}{\epsilon_0}\overline{G}(\omega)\right)\mathbf{E}_b(\omega),
\end{equation}
where we define the tensor $\overline{G}(\omega)\equiv \overline{G}(\mathbf{r},\mathbf{r},\omega)$ in terms of the free-space Green tensor~\footnote{We assume that at thermal wavelengths the cavity mirrors are not very reflective so that we can use the free-space Green's function instead of the cavity one}
\begin{multline}
    \overline{G}(\mathbf{r}_1,\mathbf{r}_2,\omega)=\frac{e^{ikr_{12}}}{4\pi r_{12}}\bigg[\left(1+\frac{i k r_{12}-1}{k^2r_{12}^2}\right)\mathbb{I}
\\+\frac{3(1-ikr_{12})-k^2r_{12}^2}{k^2r_{12}^2}\mathbf{e}_{12}\otimes\mathbf{e}_{12}
    \bigg
    ],
\end{multline}
with $\mathbf{r}_1-\mathbf{r}_2\equiv \mathbf{r}_{12}\equiv r_{12}\mathbf{e}_{12}$ and $\mathbb{I}$ the $3\times3$ identity matrix.
In Eqs.~\eqref{pomega}-\eqref{Eomega} we define the background field as
\begin{equation}
    \mathbf{E}_b(\omega) = \mathbf{E}_{\rm fl}(\omega) + \mathbf{E}_{\rm cl}(\omega),
\end{equation}
describing the thermally fluctuating part and the compound cavity-tweezer fields, which we describe as classical, non-fluctuating fields. The fluctuating electric field and dipole moments have zero mean and correlators given by the fluctuation-dissipation theorem
\begin{equation}
    \langle E_{\text{fl},j}(\omega) E_{\text{fl},k}(\omega') \rangle\propto \delta(\omega+\omega'),
\end{equation}
\begin{equation}
    \langle p_{\text{fl}, j}(\omega) p_{\text{fl}, k}(\omega') \rangle\propto \delta(\omega+\omega'),
\end{equation}
\begin{multline}
    \langle E_{\text{fl},j}(\omega) E_{\text{fl},k}^\dagger(\omega') \rangle= 
    \\
    =\delta(\omega-\omega')\frac{\hbar k^2}{\epsilon_0}2\pi (1+2n(\omega,T_{\rm EM}))\text{Im}[\overline{G}_{jk}(\omega)],
\end{multline}
\begin{multline}
    \langle p_{\text{fl}, j}(\omega) p_{\text{fl}, k}^\dagger(\omega') \rangle=\delta_{jk} \delta(\omega-\omega')2\pi \hbar\chi(1+2n(\omega,T_p)),
\end{multline}
with $T_{\rm EM}$ and $T_p$ the temperatures of the electromagnetic field and particle respectively, $n(\omega,T)$ the Bose-Einstein distribution, and with 
\begin{equation}
    \chi(\omega)\equiv\text{Im}[\alpha(\omega)]-\frac{k^3}{6\pi\epsilon_0}\vert\alpha(\omega)\vert^2.
\end{equation}

\begin{figure}[h!]
    \centering
    \includegraphics[width=\linewidth]{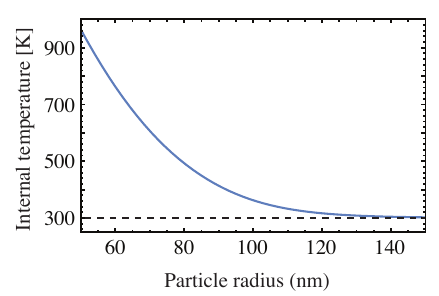}
    \caption{\textbf{Decoherence due to blackbody radiation.} Under optimal conditions to minimize the total intensity at the particle position, the internal temperature of a silica nanoparticle approaches the environmental temperature of $300$ K for particles with radii larger than $120$ nm.}
    \label{fig:blackbody}
\end{figure}

Introducing all the above definitions into Eq.~\eqref{eqFourierpE} we obtain
\begin{equation}\label{pEtwocontributions}
    \left\langle  \frac{d \mathbf{p}(t)}{dt}\cdot \mathbf{E}(0,t)  \right\rangle = \mathcal{P}_{\rm fl} + \mathcal{P}_{\rm cl},
\end{equation}
which has two contributions. The first one stems from the fluctuating fields and reads
\begin{equation}\label{Pfluctuating}
    \mathcal{P}_{\rm fl} =\hbar\int_0^\infty d\omega  \omega^4\frac{\chi(\omega)}{\pi^2 \epsilon_0 c^3}\left(n(\omega,T_{\rm EM})-n(\omega,T_p)\right).
\end{equation}
This expression describes the total power absorbed by the particle as an imbalance between the photons absorbed from the electromagnetic field $\sim n(\omega,T_{\rm EM})$ and the photons emitted into it by the particle's internal thermal fluctuations $\sim n(\omega,T_p)$. When the field and particle are at the same temperature, this term vanishes. Note that close to zero temperature a vacuum ccorrection should be included~\cite{Agrenius2023}. The second contribution in Eq.~\eqref{pEtwocontributions} describes the power absorbed from the classical field,
\begin{multline}\label{EqPcl}
    \mathcal{P}_{\rm cl} \equiv 2\int_0^\infty\frac{d\omega}{2\pi}\int_0^\infty\frac{d\omega'}{2\pi} \omega \text{Im}\Big[
    \\
    \alpha(\omega)\langle e^{-i(\omega-\omega')t}\mathbf{E}_{cl}(\omega)\left(1+\frac{k'^2}{\epsilon_0}\overline{G}^*(\omega')\right)\mathbf{E}_{\rm cl}^\dagger(\omega')\rangle
    +\\
    +
    \alpha(\omega)\langle e^{-i(\omega+\omega')t}\mathbf{E}_{\rm cl}(\omega)\left(1+\frac{k'^2}{\epsilon_0}\overline{G}(\omega')\right)\mathbf{E}_{\rm cl}(\omega')\rangle
    \Big].
\end{multline}
 In the steady state, the cavity field oscillates at the tweezer frequency $\omega_0$, and we can write
\begin{equation}
    \mathbf{E}_{\rm cl}(t)=\frac{1}{2}(E_0 + \alpha_c E_{0c})\mathbf{e}_x e^{-i\omega_0 t} + \text{c.c.}
\end{equation}
Introducing this expression into Eq.~\eqref{EqPcl}, and neglecting the contribution of the Green's tensors (which is valid for small values of $\text{Im}[\alpha]$), we find
\begin{equation}
    \mathcal{P}_{\rm cl} = \frac{\omega_0}{2}\vert E_0 + \alpha_c E_{0c}\vert^2\text{Im}[\alpha(\omega_0)],
\end{equation}
which agrees with known results \cite{Chang2010, Bateman2014, Neumeier2022}. If the permittivity has a small imaginary part, we can approximate $\chi(\omega) \approx \text{Im}\alpha(\omega)$ in Eq.~\eqref{Pfluctuating} and write a simplified equation for the steady-state temperature of the nanoparticle ($dT=dt=0$):
\begin{multline}
    -\frac{\omega_0}{2}\vert E_0 + \alpha_c E_{0c}\vert^2\text{Im}[\alpha(\omega_0)] =
    \\
    =\hbar\int_0^\infty d\omega  \omega^4\frac{\text{Im}[\alpha](\omega)}{\pi^2 \epsilon_0 c^3}\left(n(\omega,T_{\rm EM})-n(\omega,T_p)\right).
\end{multline}
Assuming the permittivity to be approximately constant across the blackbody frequency spectrum, $\text{Im}[\alpha](\omega)\approx \text{Im}[\alpha](\omega_0)$, the above equation simplifies to
\begin{equation}
    -\frac{\omega_0}{2}\vert E_0 + \alpha_c E_{0c}\vert^2 
    =
    \frac{(k_B T_{\rm EM})^5-(k_B T_{p})^5}{\hbar^4 \pi^2 \epsilon_0 c^3} 24 \zeta(5),
\end{equation}
with $\zeta(Z)$ the Riemann Zeta function ($\zeta(5)\approx 1.037$). The particle steady-state temperature is thus given by
\begin{equation}\label{Tpsteady}
    T_p \approx\left(T_{\rm EM}^5 + \frac{\hbar^4\omega_0 c^3 \epsilon_0\pi^2}{48 k_B^5 \zeta(5)} \vert E_0 + \alpha_c E_{0c}\vert^2\right)^{1/5},
\end{equation}
and is plotted in Figure \ref{fig:blackbody} as a function of the nanoparticle radius.

Blackbody decoherence is quantified by the blackbody localization parameter $\Lambda_{\rm bb}$. For typical parameters of our experiment, the contributions from the scattering of thermal photons and stimulated thermal emission are much smaller than those from absorption and emission. Including only these two processes, the total localization parameter is given by \cite{Chang2010, PinoQST2018}:
\begin{equation}
    \Lambda_{\rm bb} = \frac{4\pi^4}{189\epsilon_0 c^5}\left(\frac{k_B}{\hbar}\right)^6\left[T_p^6+T_{\rm EM}^6\right]\text{Im}[\alpha(\omega_0)],
\end{equation}
which can be computed by taking the refractive index of silica at $1550$ nm, $\epsilon = n^2$ with $n\approx 1.44+i\cdot 2.5\times10^{-9}$, and by taking the steady-state particle temperature given by Eq.~\eqref{Tpsteady}.

%\bibliography{references}


\end{document}